\documentclass[sigconf]{acmart}
\AtBeginDocument{%
  }
\setcopyright{none}
\copyrightyear{2027}
\acmYear{2027}
\acmDOI{XXXXXXX.XXXXXXX}
\acmConference[Conference]{35th ACM/SIGDA International Symposium on Field-Programmable Gate Arrays}{2027}
{California, USA}
\acmISBN{978-1-4503-XXXX-X/2018/06}
\usepackage{algorithm}
\usepackage{comment}
\usepackage[noend]{algpseudocode}
\usepackage{listings}

\usepackage{balance}
\usepackage{tikz}
\usetikzlibrary{arrows.meta,positioning,fit,calc,shapes.geometric}

\usepackage{microtype}                
\usepackage{xspace}                  
\usepackage{float}
\usepackage{graphicx}
\newcommand{\sys}{HyperWeave\xspace}
\DeclareRobustCommand*{\circled}[1]{\tikz[baseline=(c.base)]\node[circle,fill=black,text=white,inner sep=0pt,minimum size=8.5pt,font=\scriptsize\bfseries](c){#1};}
\begin{document}
\title[HyperWeave: A Python-to-FPGA Framework for Composing
  HDC Applications]{%
  \sys{}: A Python-to-FPGA Framework for Composing
  Hyperdimensional Computing Applications}
 \author{Jebacyril Arockiaraj}
 \email{arockiar@usc.edu}
 \affiliation{
   \institution{University of Southern California}
   \city{Los Angeles}
   \country{USA}
 }

  \author{Haoyang Fan}
 \email{haoyangf@usc.edu}
 \affiliation{
   \institution{University of Southern California}
   \city{Los Angeles}
   \country{USA}
 }

  \author{Bhavesh Phundkar}
 \email{mp_273@usc.edu}
 \affiliation{
   \institution{Veermata Jijabai Technological Institute}
   \country{India}
 }

 \author{Dhruv Parikh}
 \email{dhruvash@usc.edu}
 \affiliation{
   \institution{University of Southern California}
   \city{Los Angeles}
   \country{USA}
 }

 \author{Viktor Prasanna}
 \email{prasanna@usc.edu}
 \affiliation{
   \institution{University of Southern California}
   \city{Los Angeles}
   \country{USA}
 }


\begin{abstract}
Hyperdimensional computing (HDC) is a brain-inspired computing paradigm that performs element-wise operations over high-dimensional vectors, often using low-precision arithmetic. This makes it well-suited for FPGA acceleration. Existing HDC-FPGA frameworks lack either application-level composability or automatic hardware optimization. With composability, users can \emph{weave} (construct) applications using reusable HDC operations, whereas with automatic optimization, the FPGA implementation is optimized without manual intervention. We present \sys, a Python-to-FPGA framework in which users compose HDC applications from Python APIs. Each Python API maps to a parameterized HLS library function, while design-space exploration (DSE) automatically optimizes the resulting FPGA implementation under resource constraints. We further develop FPGA-optimized architectures for on-the-fly hypervector generation, recurrence-based spatial encoding, and packed streaming similarity search. Across four applications, \sys achieves up to $27.47\times$ and $15.39\times$ speedup over optimized CPU and GPU baselines, respectively, demonstrating strong \emph{performance}. \sys further improves user \emph{productivity} via reduced programming and FPGA design-space exploration effort. It also enables \emph{portability}, retargeting the same user application and DSE flow across data-center and edge FPGAs. \sys code will be open sourced.
\end{abstract}


\maketitle

\section{Introduction}

\providecommand{\cmark}{\ensuremath{\checkmark}}
\providecommand{\pmark}{\ensuremath{\circ}}
\providecommand{\xmark}{\ensuremath{\times}}

\begin{table*}[t]
\centering
\caption{Representative HDC-FPGA libraries and frameworks comparison.
$\checkmark$ = supported; $\circ$ = partial support;
$\times$ = not supported.}
\label{tab:intro_capability_knobs}
\footnotesize
\setlength{\tabcolsep}{4pt}
\renewcommand{\arraystretch}{1.0}

\begin{tabular}{@{}lccccc@{}}
\toprule
\textbf{Work} &
\shortstack{\textbf{Application-level}\\\textbf{composability}} &
\shortstack{\textbf{Automatic hardware}\\\textbf{optimization}} &
\shortstack{\textbf{Application-to-}\\\textbf{FPGA generation}} &
\shortstack{\textbf{Alternative HV generation/encoding}\\\textbf{architectures}} &
\shortstack{\textbf{Streaming off-chip}\\\textbf{similarity search}} \\
\midrule

Schmuck et al.~\cite{schmuck2019}
& \pmark & \xmark & \xmark & \cmark & \xmark \\

F5-HD~\cite{f5hd2019}
& \xmark & \cmark & \cmark & \xmark & \xmark \\

HD2FPGA~\cite{hd2fpga2023}
& \xmark & \cmark & \cmark & \xmark & \xmark \\

AeneasHDC~\cite{aeneashdc2024}
& \pmark & \xmark & \cmark & \xmark & \xmark \\

Hyle~\cite{hyle2024}
& \xmark & \xmark & \xmark & \xmark & \xmark \\


\midrule

\textbf{\sys}
& \cmark & \cmark & \cmark & \cmark & \cmark \\

\bottomrule
\end{tabular}
\end{table*}

{\looseness=-1 Hyperdimensional computing (HDC) represents data as high-dimensional vectors, called hypervectors (HVs), and performs computations through simple vector operations~\cite{Kanerva2009HD,Kleyko2023Survey}. In HDC, input data are encoded into HVs, which are combined during learning and compared through similarity search. This approach supports lightweight classification and online learning across diverse applications~\cite{HernandezCano2021OnlineHD,Kleyko2023Survey}. The structured parallelism and low-precision arithmetic make HDC well-suited to FPGAs, whose datapaths and memory organization can be specialized to the application~\cite{f5hd2019,hd2fpga2023}.\par}

The HDC encoding depends on the input modality. Spatial image encoders capture relationships among pixels~\cite{meshhd2026}, time-series encoders preserve the order of sensor measurements~\cite{emg}, and genome-sequence encoders represent nucleotide symbols and their positions~\cite{biohd2022}. HDC algorithms for the same input modality can use different \emph{HV datatypes}---binary, bipolar, real-valued, or complex-valued---with different vector operations and similarity measures~\cite{Kleyko2023Survey,heddes2023torchhd,hyle2024}. These choices affect the resulting FPGA datapath and storage requirements, leading to many possible hardware implementations. Therefore, manually supporting this design space requires significant design effort.

Existing frameworks address parts of this problem. Accelerator generators automate FPGA implementation for supported HDC applications, but do not allow users to construct new applications by composing reusable HDC functions~\cite{f5hd2019,hd2fpga2023}. More flexible HLS libraries and HDC-FPGA frameworks expose reusable HDC operations or configurable HDC models~\cite{schmuck2019,hyle2024,aeneashdc2024}, but leave hardware optimization to the user. Thus, existing approaches do not jointly provide application-level composability and automatic hardware optimization.

Table~\ref{tab:intro_capability_knobs} compares representative frameworks in terms of application-level composability, automatic FPGA design optimization, and application-to-FPGA generation, where FPGA designs are generated from user-level specifications provided through a UI or Python APIs. We further distinguish frameworks that expose alternative HV generation/encoding architectures with different computation--storage tradeoffs and those that support streaming similarity search over reference HVs stored off-chip when they exceed on-chip capacity.

We present \sys, a Python-to-FPGA framework in which users compose a wide range of HDC applications from Python APIs, each mapped to a parameterized HLS library function. Design-space exploration (DSE) automatically optimizes the resulting FPGA implementation for the target device, and \sys generates a complete HLS design without application-specific HLS or RTL development. We further develop FPGA-optimized architectures for on-the-fly hypervector generation, recurrence-based spatial encoding, and packed streaming similarity search. Users can \emph{weave} (construct) supported operations into new applications or change encoders without manually redesigning the FPGA implementation. Our major contributions in this work are:
\begin{itemize}
  \item A Python-to-FPGA framework with Python APIs for composing a wide range of applications and corresponding parameterized HLS library functions for FPGA implementation.
  
  \item An application-level DSE that jointly optimizes the architecture parameters of the corresponding HLS library functions to minimize end-to-end latency under FPGA resource constraints.
  
  \item FPGA-optimized architectures for on-the-fly hypervector generation, recurrence-based spatial encoding, and packed streaming similarity search.

  \item An evaluation across four applications and six datasets demonstrating \emph{performance}, \emph{productivity}, and \emph{portability}. \sys achieves up to $27.47\times$ and $15.39\times$ speedup over optimized CPU and GPU baselines, reduces user programming and FPGA design-space exploration effort, and retargets the same user application and DSE flow across data-center and edge FPGAs.
\end{itemize}
\section{Preliminaries}
\label{sec:prelim}

\subsection{Hyperdimensional Computing (HDC)}
\label{subsubsec:hdc}

Hyperdimensional Computing (HDC) is a family of brain-inspired computing models that represents information using high-dimensional vectors, or \emph{hypervectors} (HVs), typically with dimensionality $D$ in the range of thousands~\cite{Kanerva2009HD,Kleyko2023Survey}. Depending on the HDC model, each HV component is binary, bipolar, real-valued, or complex-valued~\cite{Kleyko2023Survey,heddes2023torchhd}. HDC models use three principal operations. \emph{Bundling} ($\oplus$) superimposes multiple HVs to produce an HV similar to its constituents; \emph{binding} ($\otimes$) associates two HVs and produces an HV dissimilar to either input; and \emph{permutation} ($\rho$) applies a fixed reordering of the HV components to represent positional information~\cite{Plate1995HRR,Joshi2017LanguageGeometry}. 


\subsection{Encoding}
\label{subsubsec:encoding}

Encoding transforms a raw input sample into an HV while preserving information relevant to the target task. An encoder typically consists of two parts: a mapping from inputs to basis HVs and a composition rule that combines those HVs into a representation of the input sample. Categorical values are commonly mapped to independent random HVs, while ordered values may instead use \emph{level} or \emph{thermometer} encodings, in which nearby values are mapped to similar HVs~\cite{Kleyko2023Survey,heddes2023torchhd}.
For example, in a multi-sensor time-series input, a sample $\mathbf{x}=[x_1,\ldots,x_m]$ can be represented using record-based encoding,
$
\mathbf{h}(\mathbf{x}) =
\bigoplus_{i=1}^{m}
\left(
\mathbf{f}_i \otimes \mathbf{v}(x_i)
\right),
$
where $\mathbf{f}_i$ is the HV associated with the sensor channel $i$, and $\mathbf{v}(x_i)$ is the HV representing its measured value $x_i$. Binding associates each sensor with its value, while bundling combines the resulting pairs into a single HV. 


\subsubsection{Spatial Encoding}
\label{subsubsec:spatial_encoding}

For image inputs, spatial encoding~\cite{meshhd2026} maps a normalized image $\mathbf{X}\in\mathbb{R}^{H\times W}$ to a $D$-dimensional bipolar HV while preserving pixel-location information. Let $\mathbf{x}=\operatorname{vec}(\mathbf{X})$ and let $\mathbf{B}\in\mathbb{R}^{HW\times D}$ denote the spatial basis, where each row corresponds to a pixel location. The encoder computes $\mathbf{a}=\mathbf{x}^{T}\mathbf{B}$ and sets $h_d=+1$ if $a_d\geq 0$, and $h_d=-1$ otherwise. The spatial basis is constructed from the two-dimensional pixel-coordinate matrix $\mathbf{P}\in\mathbb{R}^{HW\times 2}$. For each spatial scale $s$, $D/2$ spatial-frequency vectors are sampled from a scale-dependent Gaussian distribution, and the corresponding phase offsets are sampled from a uniform distribution. Let $\boldsymbol{\Omega}_s\in\mathbb{R}^{D/2\times 2}$ and $\mathbf{b}_s\in\mathbb{R}^{D/2}$ denote these frequency and phase parameters. The resulting phase matrix is
$
    \boldsymbol{\Theta}_s
    =
    \mathbf{P}\boldsymbol{\Omega}_s^{T}
    +
    \mathbf{1}\mathbf{b}_s^{T}.
    \label{eq:spatial_phase}
$
Applying cosine and sine element-wise to $\boldsymbol{\Theta}_s$ produces the $D$ basis components for that scale, and the contributions across spatial scales are accumulated to generate a bipolar HV.

\subsection{Aggregation and Similarity Search}
\label{subsubsec:similarity}

Aggregation combines encoded HVs to construct task-specific representations. For classification, HVs belonging to the same class are bundled to form a class prototype,
$
    \mathbf{p}_c =
    \bigoplus_{n:y_n=c}
    \mathbf{h}(\mathbf{x}_n),
$
where $\mathbf{p}_c$ denotes the prototype of class $c$. 
Similarity search compares a query HV against a collection of stored reference HVs. The comparison measure depends on the HV representation. Hamming distance is commonly used for binary HVs, whereas dot-product and cosine similarity are used for bipolar and real-valued HVs~\cite{Kleyko2023Survey,heddes2023torchhd}. For classification, inference selects the class prototype with the highest similarity,
$
\hat{y} =
\arg\max_c
s\left(
\mathbf{h}(\mathbf{x}),\mathbf{p}_c
\right),
$
or equivalently, the minimum distance when a distance metric is used.

\section{Related Work}
\label{sec:related}

\begin{figure*}[t]
    \centering
    \includegraphics[width=\textwidth]{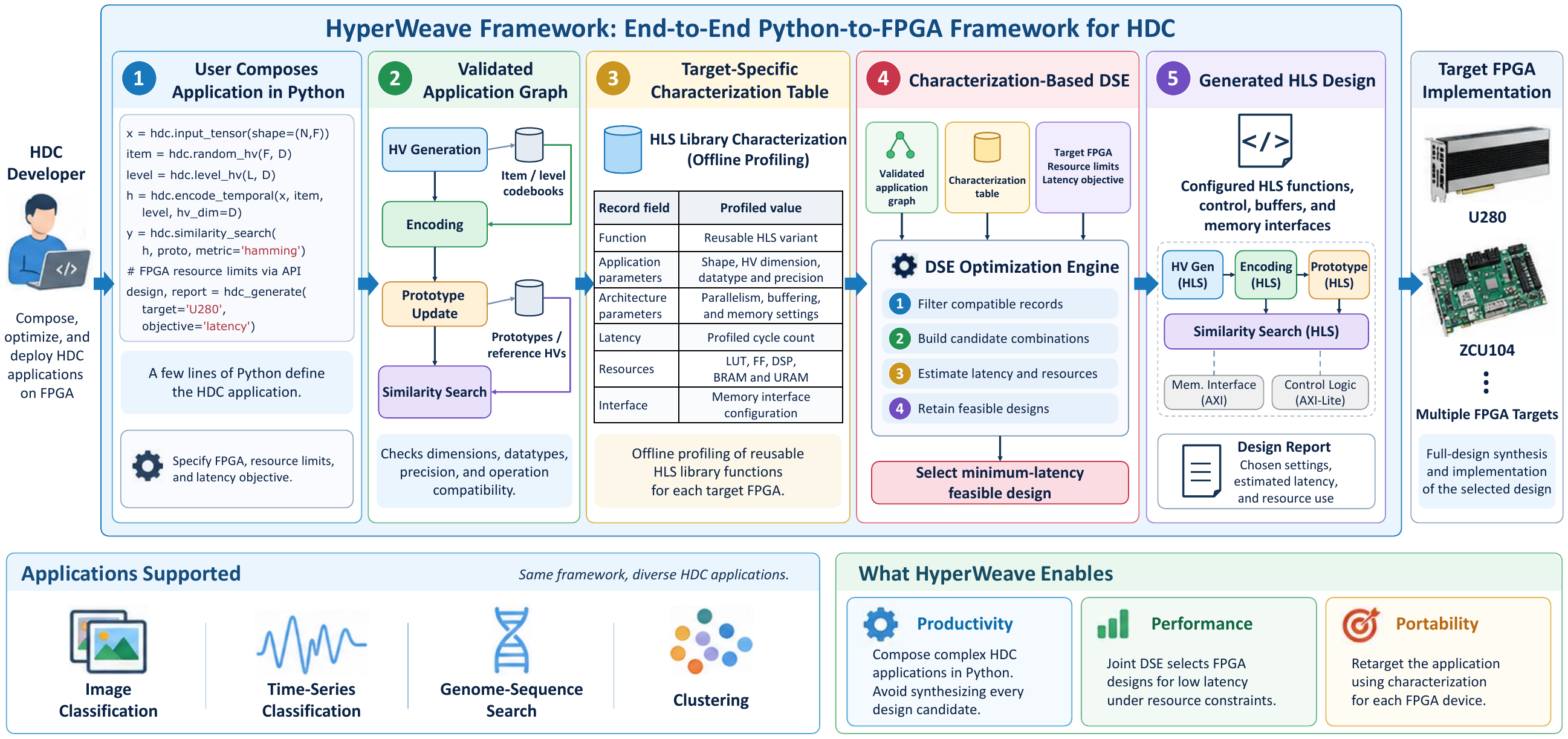}
    \caption{Overview of \sys: users compose HDC applications in Python, and DSE uses target-specific characterization tables to generate a latency-optimized HLS design for the target FPGA.}
    \label{fig:framework}
\end{figure*}

Hyperdimensional computing (HDC) has emerged as a lightweight alternative to conventional machine-learning approaches for a broad range of applications across biosignal analysis, image classification, cybersecurity, natural language understanding, and TinyML debugging~\cite{static-encoding-1-programmable-hdc, static-encoding-2-seizure-det, static-encoding-3-colal-learning-secure-hdc, static-encoding-6-genie-hd, static-encoding-7-efficient-human-activity-recognition-hdc-imani, static-encoding-8-distri-HD, static-encoding-9-hdc-framework-image-descriptors-cvpr, static-encoding-11-imani-scalable-edge-hdc, ghanathe2024debug}. These characteristics have motivated numerous HDC hardware accelerators~\cite{E3HDC, FACH, DistriHD, HyperGraf, nysx2025, ImageHD, pinge2024rapidoms, liu2019hdc}. However, these designs are typically specialized to a particular workload and hardware organization, making the development of new HDC accelerators a significant design effort. To reduce this design effort, several frameworks automate the generation of HDC-FPGA designs. F5-HD~\cite{f5hd2019} generates a synthesizable HDC classifier by configuring a predefined hardware template according to the user-provided resource and performance constraints. HD2FPGA~\cite{hd2fpga2023} extends this approach to clustering. However, both frameworks are built around predefined applications, which limit their use in constructing new HDC applications. Hyle~\cite{hyle2024} instead provides reusable HLS implementations of HDC operations, allowing users to construct custom accelerators. However, the user must explicitly specify optimization directives, such as datapath width and other HLS pragmas. AeneasHDC~\cite{aeneashdc2024} further broadens the supported HDC model space with configurable HV representations, encoding schemes, similarity measures, and element-, feature-, and class-level parallelism. However, these parallelism parameters are provided by the user.
Thus, as shown in Table~\ref{tab:intro_capability_knobs}, existing HDC-FPGA frameworks do not jointly support application-level composability, automatic hardware optimization, and application-to-FPGA generation. In contrast, \sys enables users to compose diverse HDC applications through Python APIs without writing application-specific HLS or RTL. The framework then uses DSE to optimize hardware configurations under target FPGA resource constraints and automatically generates the corresponding HLS design. Beyond conventional HDC operations, the \sys HLS library incorporates alternative HV generation and encoding architectures and supports efficient off-chip access for applications~\cite{biohd2022} with a large set of reference-HVs.

\section{\sys Framework}
\label{sec:framework}

\begin{table*}[t]
\centering
\caption{Parameterized library function organized by HDC stage. Application
parameters define the HDC computation, while architecture parameters select its
FPGA realization.}
\label{tab:functions}
\scriptsize
\setlength{\tabcolsep}{3pt}
\renewcommand{\arraystretch}{1.0}
\begin{tabular}{@{}p{0.14\textwidth} p{0.27\textwidth}
                    p{0.28\textwidth} p{0.25\textwidth}@{}}
\toprule
\textbf{HDC stage} &
\textbf{Library functions} &
\textbf{Application parameters} &
\textbf{Architecture parameters} \\
\midrule
\textbf{S1: Hypervector generation} &
\texttt{random\_hv}, \texttt{on\_the\_fly\_random\_hv},
\texttt{level\_hv}, \texttt{on\_the\_fly\_level\_hv} &
HV family and dimension; codebook or level count; selected index; generation
seed where applicable &
Element datatype; dimension parallelism; stored or on-the-fly realization \\

\addlinespace[2pt]
\textbf{S2: Hypervector encoding} &
\texttt{quantize}, \texttt{bind}, \texttt{permute},
\texttt{sequence\_encoding}, \texttt{spatial\_encoding},
\texttt{spatial\_encoding\_optimized} &
Quantization range/levels; HV family and dimension; permutation shift;
sequence length/symbol count; image dimensions and spatial scales &
Feature/HV datatypes; dimension parallelism; stored/on-the-fly codebook choice;
spatial-basis storage and channels; frequency/scale parallelism \\

\addlinespace[2pt]
\textbf{S3: Prototype generation} &
\texttt{bundle}, \texttt{threshold}, \texttt{initialize\_centroids},
\texttt{update\_prototype}, \texttt{retrain\_prototype},
\texttt{convergence\_check} &
HV family and dimension; prototype/sample count; class or cluster assignment;
threshold rule; convergence threshold &
Input, accumulator, and prototype datatypes; dimension and prototype
parallelism \\

\addlinespace[2pt]
\textbf{S4: Similarity search} &
\texttt{similarity\_search}, \texttt{compute\_prototype\_inv\_norms},
\texttt{real\_similarity\_search} &
HV representation and dimension; candidate count; prototype inverse norms
where required &
Query/prototype/score datatypes; dimension and candidate parallelism; external
memory channels and buffering for streaming search \\
\bottomrule
\end{tabular}
\end{table*}

\sys is a Python-to-FPGA framework for composing HDC applications via the library functions developed in this work. It enables HDC developers to quickly generate optimized FPGA implementations without requiring expertise in hardware design. 

\subsection{Framework Overview}
\label{sec:framework-overview}

As shown in Figure~\ref{fig:framework}, users define HDC applications in Python by composing APIs described in Section~\ref{sec:functions}. Users specify application parameters described in Section~\ref{subsec:app_params}.
The user also specifies the target FPGA, resource constraints, and optimization objective. In this work, the objective is to minimize the end-to-end latency of the FPGA implementation under these constraints. Each Python API function has a corresponding parameterized HLS library function. This includes both basic HDC operations and higher-level functions such as encoders, whose internal computation and memory accesses can be optimized together. \sys records the function invocations and their data dependencies, checks that connected functions have compatible input and output dimensions, datatypes, precision, and function settings, and maps the validated functions to their corresponding HLS functions. The framework uses target-specific characterization tables built offline from the HLS library (Figure~\ref{fig:framework}). The tables record latency and resource use over supported application and architecture parameters for each FPGA target. For a given application, design-space exploration (DSE) retrieves records in the table matching its parameters and target, then jointly selects compatible HLS configurations to minimize the estimated end-to-end latency under the given resource constraints. This search uses stored records rather than synthesizing every candidate application, and the records can be reused across compatible applications. The selected architecture parameters include parallelism, buffering, memory placement, and banking. Expert users may constrain individual settings while DSE selects the remaining parameters. The framework instantiates the selected HLS functions and generates the required control logic, intermediate buffers, and memory interfaces as a complete HLS design. The accompanying report includes the selected architectural parameters, the estimated latency, and resource usage. Full-design synthesis and validation are then performed for the selected design. Section~\ref{sec:user-workflow} illustrates the user interface. The library functions and hardware architectures are described in Sections~\ref{sec:functions} and~\ref{sec:arch}, respectively. Section~\ref{sec:composition-mapping} details validation, characterization, DSE, HLS generation, and reporting.

\subsection{User Workflow and API}
\label{sec:user-workflow}

The Python API provides functions for HV generation, encoding, prototype
generation and updates, and similarity search. Users combine only the
functions required by their application. Prototype-generation functions
construct or update class prototypes, clustering centroids, or reference
HVs during training; inference uses precomputed representations directly.
The Python example in Figure~\ref{fig:framework} illustrates inference for time-series
classification. The input window contains $N$ time steps and $F$ features
per step; $D$ is the HV dimension, $L$ is the number of quantization levels,
and $K$ is the number of classes. Feature and level HVs encode the ordered
input window into a binary query HV. Similarity search returns the index
of the class prototype with minimum Hamming distance as the predicted
label. The example assumes that the prototype memory contains class HVs
learned using the same encoding.
After defining the computation, the user calls \texttt{hdc.validate()} to
check the specification. The call to \texttt{hdc.generate()} supplies the
FPGA target and latency objective, invokes DSE, and returns the configured
HLS design and report. No architecture parameters need to be specified in
this example; DSE selects them automatically (See Section~\ref{sec:dse}).

\section{Parameterized Library}
\label{sec:functions}

\sys provides Python APIs for composing HDC applications and
corresponding parameterized HLS library functions for FPGA implementation. Application parameters specify the HDC computation, while
architecture parameters define its FPGA realization. DSE then selects these architecture parameters to minimize end-to-end latency under FPGA resource constraints. 

\subsection{Library Functions}

The library covers four stages of an HDC application: hypervector generation,
hypervector encoding, prototype generation, and similarity search.
Table~\ref{tab:functions} organizes the HLS library functions
by these stages and separates their application parameters from architecture
parameters. Several complete encoders, including sequence and spatial
encoders, are exposed directly to enable joint optimization of their internal operations and memory
accesses. 
\emph{S1} supplies the random and level HVs used by an encoder. Stored codebooks are
created by the Python utilities \texttt{generate\_random\_codebook} and
\texttt{generate\_level\_codebook}; the corresponding library functions either
read an indexed HV from these codebooks or generate it on the fly, as described in Section~\ref{sec:arch}.
\emph{S2} transforms an input sample into a query HV. Basic functions quantize values,
bind HVs, and encode position through permutation. The library also provides
complete sequence and spatial encoders. Spatial encoding can use a stored basis
or reconstruct it from compact recurrence constants; the Python utilities
\texttt{generate\_spatial\_basis} and
\texttt{generate\_spatial\_recurrence\_constants} generate these data.
Bundling and thresholding are shared operations used both while forming query
HVs and while constructing stored prototypes.
\emph{S3} constructs or updates class prototypes and clustering centroids. It supports
accumulation and thresholding, centroid initialization, prototype updates and
retraining, and convergence checking. The Python utility
\texttt{generate\_centroid\_indices} provides the sample indices used for
centroid initialization. During inference, S3 may be omitted when the required
prototypes or reference HVs have already been generated and stored.
\emph{S4} compares a query HV against stored representations. \texttt{similarity\_search}
supports binary and bipolar prototypes, while \texttt{real\_similarity\_search}
supports integer and fixed-point prototypes using inverse norms computed by
\texttt{compute\_prototype\_inv\_norms}. The specialized buffered and streaming
external-memory implementations used for large reference sets are described in
Section~\ref{sec:arch}.

\subsection{Application Parameters}
\label{subsec:app_params}

Application parameters define the computation performed by the functions shown in
Table~\ref{tab:functions}. For S1, they specify the HV family and dimension,
codebook or level count, generation method, and seed. For S2, they specify the
quantization range and levels, binding representation, permutation, sequence
length, and spatial-encoding dimensions and scales. S3 parameters describe the
prototype or sample counts, class or cluster assignments, threshold behavior,
and convergence criterion. S4 parameters specify the HV representation,
candidate count, and the information required by the selected similarity
computation. 

\subsection{Architecture Parameters}

Architecture parameters determine how a function is implemented on the target
FPGA. Across S1--S3, the main
choices include element and accumulator datatypes and parallelism across HV
dimensions. Sequence encoding additionally selects stored or on-the-fly
HV generation. Spatial encoding exposes the channel configuration
for the basis, while the optimized spatial encoder exposes frequency- and
scale-level parallelism. Similarity search independently exposes dimension and
candidate parallelism together with the datatypes used for the query,
prototypes, and accumulated scores. For large off-chip reference sets, the
streaming implementation additionally exposes memory-channel and buffering
choices. DSE selects among these architecture settings, while expert users may
constrain individual choices. Their hardware realization is described in
Section~\ref{sec:arch}.

\section{FPGA-Optimized HDC Architectures for Library Functions}
\label{sec:arch}

In \sys, the functions described in Section~\ref{sec:functions} are implemented as parameterized HLS library functions. These functions incorporate FPGA-specific optimizations, including stage fusion in encoding, quantization, and balanced tree reductions for similarity search. This section focuses on three major architectures developed for the library: on-the-fly HV generation, spatial HV encoding, and packed streaming similarity search.

\subsection{On-the-Fly Hypervector Generation}
\label{sec:parallel_otf_generation}

\begin{figure}[t]
    \centering
    \includegraphics[width=0.9\columnwidth]{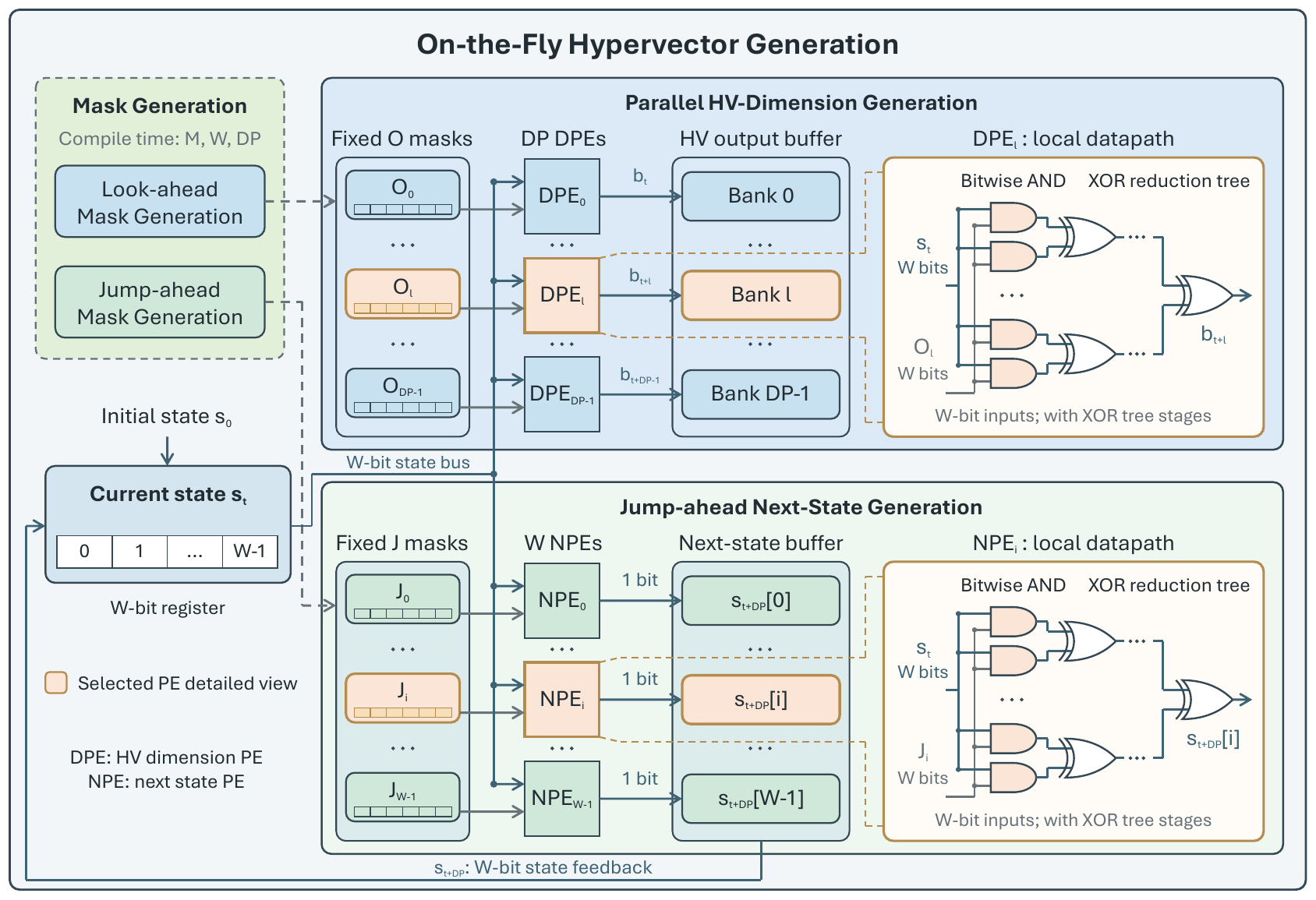}
    \caption{On-the-fly hypervector generation.}
    \label{fig:parallel_otf_generation}
\end{figure}

In HDC encoding, HV generation maps each input feature or symbol to a randomly generated $D$-dimensional hypervector (HV). These HVs are typically stored in a codebook, requiring $F\times D$ bits for $F$ binary HVs. To avoid this storage overhead and the associated BRAM energy, on-the-fly HV generation has been explored~\cite{schmuck2019,tang2026dystohd, saeidi2026high, yu2025zrhdc, E3HDC}. E$^3$HDC~\cite{E3HDC} generates a complete HV per cycle using $D$ generator registers, while ZRHDC~\cite{yu2025zrhdc} generates seed segments using parallel LFSRs and expands them through shift--flip operations. To support different FPGA resource budgets and application latency requirements, \sys parameterizes generation parallelism independently of $D$. We implement this using a $W$-bit Galois LFSR with compile-time look-ahead and jump-ahead logic to generate $DP$ consecutive HV dimensions per iteration. 

For a given state $s_t$, the Galois LFSR outputs the least-significant state bit $b_t=s_t[0]$ as the HV dimension $HV[t]$. It then updates the state as $s_{t+1}=(s_t\gg1)\oplus(b_tM)$, where $M$ is the feedback mask, to generate the next output $HV[t+1]=s_{t+1}[0]$. This sequential process generates one HV dimension per state update. Since $M$ is fixed for a standard Galois LFSR, the recurrence can be expanded symbolically at compile time to express each future output $b_{t+l}$ as an XOR of selected bits of $s_t$. These dependencies define the look-ahead masks $O_l$, allowing $DP$ consecutive dimensions to be computed in parallel as $b_{t+l}=\operatorname{XORreduce}(s_t\mathbin{\&}O_l)$, for $0\leq l<DP$. For the next iteration, the same procedure derives a jump-ahead mask $J_i$ for each bit $i$ of the full LFSR state $s_{t+DP}$. As shown in Figure~\ref{fig:parallel_otf_generation}, the generator consists of a $W$-bit state register, $DP$ Dimension Processing Elements (DPEs), and jump-ahead state-update logic, where $W$ denotes the LFSR state width. The state register holds the current state $s_t$ and fans out to the DPE array. Each DPE $l$ performs a bitwise AND between $s_t$ and $O_l$, followed by an XOR reduction, to generate the corresponding output $b_{t+l}$. In parallel, the jump-ahead logic uses the masks $J_i$ to compute each bit of $s_{t+DP}$ through AND and XOR-reduction operations. The resulting state is written back to the state register for the next iteration. The $DP$ generated dimensions are written concurrently to $DP$-banked output storage to avoid port conflicts. The generator produces a $D$-dimensional HV in $\lceil D/DP\rceil$ iterations. Thus, the architecture replaces BRAM-based codebook storage with on-the-fly AND/XOR logic, while increasing $DP$ reduces generation latency at the cost of additional DPEs and output banks, exposing a resource--latency tradeoff.

\subsection{Spatial Hypervector Encoding Architectures}
\label{sec:spatial_recurrence}

\begin{figure}[t]
    \centering
    \includegraphics[width=0.82\columnwidth]{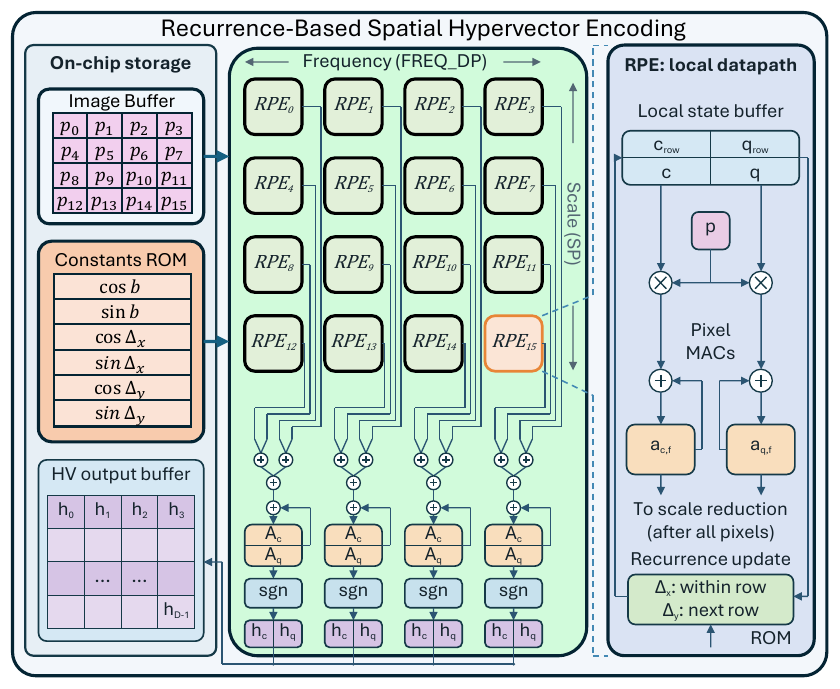}
    \caption{Recurrence-based spatial hypervector encoding.}
    \label{fig:spatial_recurrence}
\end{figure}

To encode spatially structured data such as images, the spatial encoder described in Section~\ref{subsubsec:spatial_encoding} performs matrix--vector multiplication between the flattened input image $\mathbf{x}\in\mathbb{R}^{HW}$ and the spatial basis matrix $\mathbf{B}\in\mathbb{R}^{HW\times D}$, generating a $D$-dimensional HV. Storing this basis requires $HWD B_{\mathrm{basis}}$ bits, where $B_{\mathrm{basis}}$ is the number of bits per basis value. For $H=W=28$, $D=10{,}000$, and FP32 basis values, this corresponds to 31.36 MB, exceeding the on-chip memory capacity of edge FPGAs such as the ZCU104. We therefore develop two FPGA architectures that differ in how the basis values are provided to the encoding datapath. The first architecture stores the basis matrix $\mathbf{B}$ in external memory and streams it as packed words that match the memory interface width. With a 512-bit interface and FP32 basis values, each word contains 16 basis elements, which are multiplied by the current pixel and accumulated into 16 projection dimensions in parallel. Basis transfers from DDR are overlapped with projection computation using the packed streaming architecture described in Section~\ref{subsec:packed_streaming_similarity}. 

{\looseness=-1 The second architecture reconstructs the basis matrix from recurrence constants stored on-chip. Following the basis construction in Section~\ref{subsubsec:spatial_encoding}, the uniformly spaced $H\times W$ pixel grid yields fixed horizontal and vertical phase increments for each scale--frequency pair,
$
    \theta(r,c+1)=\theta(r,c)+\Delta_x,
    \theta(r+1,c)=\theta(r,c)+\Delta_y.
$
The corresponding cosine and sine states are advanced as
$
    c'=c\cos\Delta-q\sin\Delta,
    q'=q\cos\Delta+c\sin\Delta.
$
where $c$ and $q$ denote the current cosine and sine values, respectively, and $\Delta\in\{\Delta_x,\Delta_y\}$. The initial cosine and sine values specify the basis contributions at the first pixel; $\cos\Delta_x$ and $\sin\Delta_x$ advance them across columns, while $\cos\Delta_y$ and $\sin\Delta_y$ advance the row origin between rows. Thus, six constants reconstruct the cosine and sine basis contributions over all $HW$ pixel locations for one scale--frequency pair. With $D/2$ frequencies per scale and $S$ scales, the on-chip recurrence-constant ROM contains $S(D/2)$ words of $6B_{\mathrm{rec}}$ bits each, where $B_{\mathrm{rec}}$ is the bit width of each recurrence constant. Figure~\ref{fig:spatial_recurrence} illustrates the recurrence-based spatial HV encoding architecture, which consists of an $SP\times FREQ\_DP$ array of Recurrence Processing Elements (RPEs) to exploit scale- and frequency-level parallelism. A register holds the current pixel and is read by all RPEs. Each RPE processes one scale--frequency pair, maintaining current-position states $(c,q)$ and row-origin states $(c_{\mathrm{row}},q_{\mathrm{row}})$. Two multiply--accumulate (MAC) units multiply the current pixel by $c$ and $q$, respectively, and accumulate the products into separate cosine and sine projections. 
The six recurrence constants for each scale--frequency pair are packed into a single word in a BRAM-based ROM, allowing all six constants to be read in a single ROM access. The constants ROM, recurrence-state buffers, and projection accumulators are partitioned across the scale and frequency dimensions to support independent parallel memory accesses.
For each pixel, the RPE array processes $SP$ scales in parallel and traverses the $D/2$ frequencies in groups of $FREQ\_DP$. These groups are interleaved across pipeline iterations to avoid consecutive updates to the same recurrence states and projection accumulators. After all groups have processed the $HW$ pixels, the cosine and sine projections are reduced across the $SP$ scale lanes for each frequency. The reduced projections are accumulated across all $S$ scales and thresholded to produce the final bipolar HV. Therefore, stored-basis encoding is limited by off-chip memory bandwidth, whereas recurrence-based encoding eliminates basis transfers and can exploit additional FPGA resources to reduce latency by increasing scale and frequency parallelism. This allows the DSE to select the architecture and its parameters under the target FPGA's resource constraints.\par}

\subsection{Packed Streaming Similarity Search}
\label{subsec:packed_streaming_similarity}

\begin{figure}[t]
    \centering
    \includegraphics[width=\columnwidth]{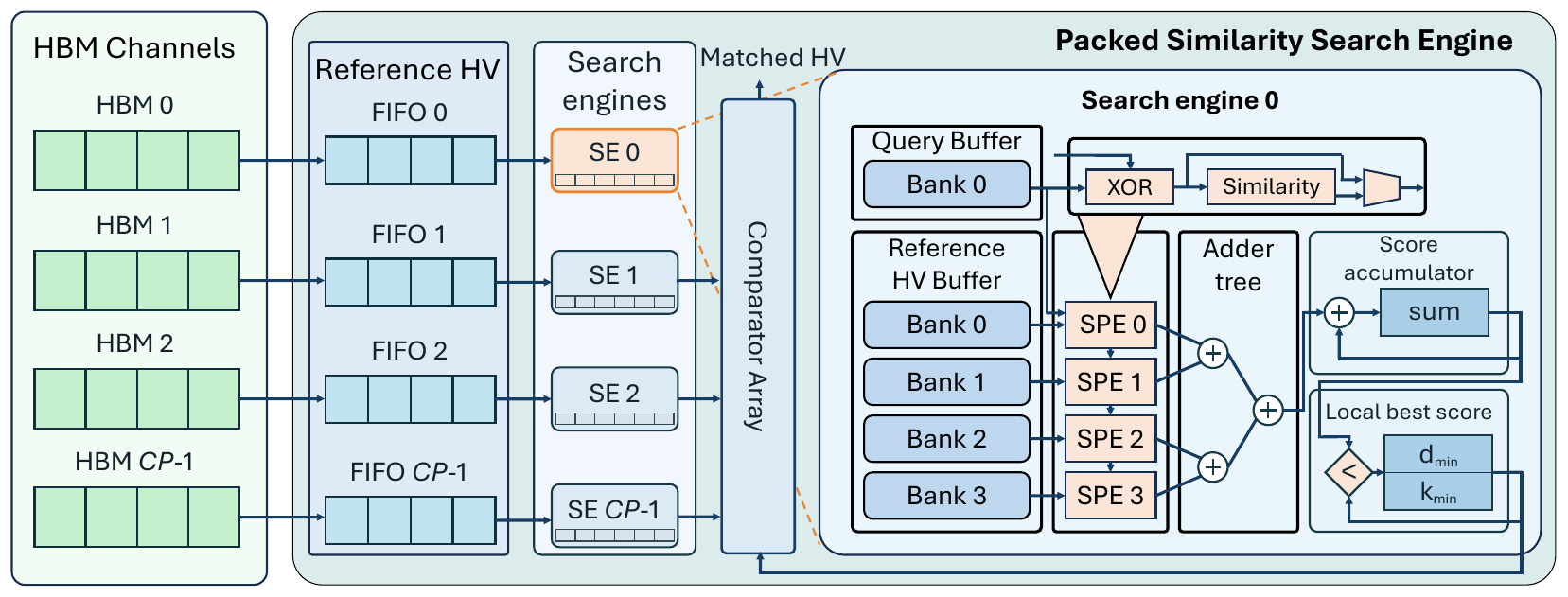}
    \caption{Packed streaming similarity search.}
    \label{fig:packed_streaming_similarity_search}
\end{figure}

Similarity search compares a query HV against a set of reference HVs and returns the best-matching reference HV. In applications with large reference sets, the references cannot be retained on-chip and must be streamed from off-chip memory such as HBM. Figure~\ref{fig:packed_streaming_similarity_search} illustrates the proposed architecture, which consists of \(CP\) parallel search engines. Each search engine is connected to a separate HBM pseudo-channel and processes a disjoint subset of the references. A FIFO between each HBM pseudo-channel and its search engine decouples memory access from computation, allowing reference loading and similarity evaluation to overlap. 
To utilize the memory-interface width, reference HV elements are packed into $HBM\_WBITS$-bit words, each containing $SPE=\lfloor HBM\_WBITS/X\rfloor$ elements, where $HBM\_WBITS$ is the memory transfer width and $X$ is the reference-element precision. Within each search engine, $SPE$ parallel search PEs process the packed reference elements. The query HV is stored on-chip and cyclically partitioned into $SPE$ banks, allowing each PE to access its corresponding query element in parallel.
{\looseness=-1 For each incoming word, every search PE computes one dimension-wise similarity term. Binary references use an XOR-based mismatch term, whereas signed references use the query bit to select either the reference value or its negation. A balanced reduction tree combines the \(SPE\) terms into a partial score for the current HBM word. Partial scores from all words belonging to the same reference are accumulated to form their complete similarity score. Each search engine compares the reference scores and retains its local best score and index. Once all assigned references have been evaluated, the winner-selection unit compares the local winners from the parallel search engines to select the best-matching reference.\par}

\section{Application Composition and DSE}
\label{sec:composition-mapping}
\label{sec:dse}

This section describes application composition and validation,
target-specific characterization, application-level DSE and HLS generation,
and support for extensibility and portability in \sys (Figure~\ref{fig:framework}).

\subsection{Application Composition}
\label{sec:application-composition}

Users compose the Python APIs described in
Sections~\ref{sec:framework} and~\ref{sec:functions} and specify the application
parameters, target FPGA, and resource constraints. Each Python API maps to a parameterized HLS library function. For example, the temporal encoder API maps to a single HLS library function that
fuses HV generation, binding, permutation, bundling into one pipeline and
overlaps memory accesses with computation (Section~\ref{sec:arch}).
The functions in an application read the outputs of preceding functions and
may share stored codebooks or reference HVs. \sys records these relationships in an \emph{application
graph}, whose nodes represent function invocations and whose edges represent
their data dependencies. In the Python example
(\circled{1} in Figure~\ref{fig:framework}), the temporal encoder produces the query HV,
which similarity search compares against the stored class prototypes.
Validation checks that each function receives data with the required shape, HV
dimension, datatype, and precision, and that its settings match the
application specification. The resulting \emph{validated application graph}
specifies the computation and required data, while DSE selects the
architecture parameters.

The HLS library functions execute sequentially, with each function completing
before the next begins. In the generated HLS design, a top-level function
invokes the HLS library functions in this order, and each edge of the
application graph becomes an intermediate buffer that holds the producer's
output, such as the query HV, until the consumer reads it. Shared codebooks and
reference HVs are stored once, on-chip or in off-chip memory, and accessed by
every function that uses them. Within a function, the architectures in
Section~\ref{sec:arch} process HV dimensions in parallel, pipeline loop
iterations, and overlap data loading with computation. Application latency is
therefore the sum of the function latencies, and DSE minimizes this end-to-end
latency.

\subsection{Target-Specific Characterization}
\label{sec:target-characterization}

Combining the architecture choices available to each function creates a large
space of FPGA implementations. Synthesizing and implementing each one would
make DSE expensive and largely redundant, since many FPGA implementations share
the same function configurations. \sys therefore characterizes each HLS library
function separately and reuses these results to estimate the latency and
resource utilization of complete applications.

{\looseness=-1 \sys profiles the parameterized HLS library functions offline and stores the
results in a target-specific characterization table (\circled{3} in
Figure~\ref{fig:framework}). Profiling is performed for a given FPGA target and
clock at the application parameters required by the function. It sweeps
representative architecture parameters, including the architectures in
Section~\ref{sec:arch}, to capture different latency--resource tradeoffs.\par}

Each profiled configuration forms one table row, identified by its HLS library
function, application and architecture parameters, FPGA, and clock. It records
the latency of one invocation at the specified input sizes and the corresponding
LUT, FF, DSP, BRAM, and URAM utilization. It also records the memory interface
configuration, off-chip memory footprint, and bandwidth demand. Configurations that fail synthesis or miss the target clock are
excluded.

For a given application, DSE retrieves the compatible rows and combines their
recorded latency and resource utilization to estimate those of the complete
application (Section~\ref{sec:dse-generation}). A row is reusable wherever the
function appears with identical application parameters and memory interface
configuration on that FPGA and clock. New applications therefore reuse existing
profiling results and require characterization only for function configurations
absent from the table. Profiling cost thus grows with the number of function
configurations, whereas the number of application-level combinations grows
exponentially with the number of functions (Section~\ref{sec:eval-exploration}).

\subsection{Application-Level DSE and HLS Generation}
\label{sec:dse-generation}

{\looseness=-1 The fastest configuration of each function may collectively exceed the FPGA's
resource or memory limits, and increasing parallelism in one function reduces
the resources available to others. DSE therefore jointly selects the
architecture parameters of each HLS library function to minimize the estimated
end-to-end latency under the user-specified resource, memory capacity, and
bandwidth constraints.\par}

DSE first retrieves, for each function, the table rows matching its application
parameters. It then builds configurations in execution order, where each
\emph{partial configuration} covers the functions processed so far and is
extended with every compatible row for the next function. When adding a
function, DSE also selects its memory placement, banking, and buffering,
preserving earlier choices for shared data, and checks that its memory interface
is compatible with those of preceding functions.

After each addition, DSE updates the estimates of the partial configuration.
Its latency is the sum of the recorded function latencies
(Section~\ref{sec:application-composition}), which already include any overlap
between memory accesses and computation within each function. A function
invoked repeatedly, such as across training iterations, contributes its latency
per invocation but its resources only once. Codebooks and reference HVs shared
by several functions are stored once, and memory capacity must accommodate the persistent and
intermediate data present at the same time. Because functions execute
sequentially, the bandwidth required on each memory interface is the largest
demand among the functions using it. DSE discards a partial configuration as
soon as these estimates violate a constraint.

Many partial configurations still satisfy the constraints, and their number
grows with each added function. DSE therefore prunes them after each step. It
first groups partial configurations by the choices that constrain the remaining
functions: the location and format of shared data and the interfaces. For
example, storing the class prototypes on-chip or in HBM determines which
similarity-search architectures remain available
(Section~\ref{subsec:packed_streaming_similarity}), so configurations that
differ in this choice are placed in separate groups. Configurations within a
group differ only in choices that do not affect the remaining functions, such as
the parallelism of functions already added, so they can be compared directly.
DSE keeps only the Pareto-optimal configurations in each group, removing a
configuration when an alternative in the group is at least as good in latency,
resource utilization, memory footprint, and bandwidth demand, and strictly
better in at least one. A group can therefore retain several configurations, including slower
ones that use fewer resources and leave room for more parallelism in later
functions. For large design spaces, DSE also caps the number of configurations
retained per step, keeping both the fastest and the most resource-efficient
ones.

Once all functions have been added, DSE selects the retained configuration with
the lowest estimated end-to-end latency. \sys instantiates the corresponding HLS
library functions with the selected architecture parameters and generates the
execution sequence, intermediate buffers, and memory interfaces as a complete
HLS design. Because characterization does not capture optimizations across
function boundaries, these estimates are conservative. The HLS design then
undergoes full-design synthesis and implementation, with checks of
functionality, resource utilization, and timing. The accompanying report records
the selected architecture parameters and distinguishes the estimates from
full-design results.

\subsection{Extensibility and Portability}
\label{sec:reuse-retargeting}

To add a new function, a developer supplies its Python API, the corresponding
parameterized HLS library function, its supported parameters, and its input and
output interfaces. Once characterized, the new function participates in the
same validation, DSE, and HLS generation as existing functions.
Retargeting to a new FPGA keeps the Python application and HLS library
functions unchanged, adapts the device-specific memory interfaces, such as HBM
on the U280 and DDR4 on the ZCU104, and characterizes the required
configurations for the new device and clock. DSE then selects the lowest-latency
configuration under the new device constraints, so the same application is
optimized for different FPGAs without modifying its Python code
(Section~\ref{sec:eval-retargeting}).
\section{Experimental Evaluation}
\label{sec:exp_eval}
We evaluate the proposed library along three dimensions:
\emph{performance}, \emph{portability}, and \emph{productivity}.
We evaluate performance at the library function level in
Section~\ref{sec:eval-kernels} and at the end-to-end application level in
Section~\ref{sec:eval-applications}. We evaluate cross-platform portability
in Section~\ref{sec:eval-retargeting}, and assess productivity through the
effectiveness of DSE in reducing hardware exploration effort in
Section~\ref{sec:eval-exploration}.

\subsection{Experimental Setup}
\label{sec:eval-setup}

\subsubsection{Applications and Datasets}


We evaluate \sys on four HDC applications: image classification, time-series classification, clustering, and genome sequence search. These applications demonstrate application-level composability through different combinations of HDC library functions, while spanning HV representations and reference set sizes with varying computational and memory requirements. Tables~\ref{tab:application-config} and \ref{tab:dataset-config} summarize the HDC configurations and dataset parameters of these applications. In Table~\ref{tab:dataset-config}, $H$ and $W$ are image height and width, $S$ is the number of spatial encoding scales, $E$ is the training epoch count, $F$ denotes input features, $L$ is the number of level HVs,  $N$ the temporal $N$ gram length, $N_s$ the sample count, and $E_{\max}$ the maximum clustering iterations. For genome search, $Q$ is the number of bases per sequence window, $P$ is the number of encoded windows bundled into each reference HV, and stride the shift between windows. 
\begin{table}[t]
\centering
\caption{HDC configurations for the four evaluated applications.} 
\label{tab:application-config}
\footnotesize
\setlength{\tabcolsep}{2.2pt}
\renewcommand{\arraystretch}{1.08}

\begin{tabular}{@{}p{0.24\columnwidth} c c p{0.21\columnwidth} p{0.18\columnwidth}@{}}
\toprule
\textbf{Application} &
\textbf{$D$} &
\textbf{Type} &
\textbf{Encoding} &
\textbf{Similarity} \\
\midrule

Image classification
& 10{,}000
& Bipolar
& Spatial
& Cosine \\

Time-series cls.
& 256
& Binary
& Record +\allowbreak temporal
& Hamming \\

Clustering
& 1{,}024
& Bipolar
& Record
& Cosine \\

Genome search
& 10{,}000
& Binary/Bipolar
& Sequence
& Hamming/Cosine \\

\bottomrule
\end{tabular}
\end{table}

\begin{table*}[t]
\centering
\caption{Datasets and application-specific configurations used in the evaluation.}
\label{tab:dataset-config}
\footnotesize
\setlength{\tabcolsep}{10pt}
\renewcommand{\arraystretch}{1.08}

\begin{tabular}{l l l l l}
\toprule
\textbf{Dataset} &
\textbf{Application} &
\textbf{Input Type} &
\textbf{Application Parameters} &
\textbf{Reference HV} \\
\midrule

MNIST~\cite{deng2012mnist}
& Image classification
& Image
& $H=W=28,\ S=7,\ E=50$
& 10 \\

Fashion-MNIST~\cite{xiao2017fashion}
& Image classification
& Image
& $H=W=28,\ S=7,\ E=50$
& 10 \\

EMG~\cite{emg}
& Time-series classification
& EMG sensor
& $F=4,\ L=21,\ N=4$
& 5 \\

Hepta~\cite{hepta}
& Clustering
& 3D point-cloud
& $F=3,\ L=20,\ N_s=212,\ E_{\max}=50$
& 7 \\

E.\ coli~\cite{nih_sarscov2, biohd2022}
& Genome sequence search
& DNA
& $Q=200,\ P=200,\ \mathrm{stride}=100$
& 233 \\

Human chr14~\cite{nih_sarscov2, biohd2022}
& Genome sequence search
& DNA
& $Q=200,\ P=200,\ \mathrm{stride}=100$
& 4{,}529 \\

\bottomrule
\end{tabular}
\end{table*}

\subsubsection{FPGA and Baseline Platforms}
\label{sub:baseline_platforms}

We implement the proposed HDC library on an AMD Zynq UltraScale+ ZCU104 FPGA~\cite{zcu104} and an AMD Alveo U280 FPGA~\cite{u280},
representative of edge-class and data-center FPGAs, respectively. The library is designed using High-Level Synthesis (HLS)
and synthesized using AMD Vitis Unified IDE v2024.2~\cite{AMD_Vitis_Unified_IDE_2024_2} with a 300\,MHz clock. 
Table~\ref{tab:baseline-platforms} summarizes
the FPGA, CPU, and GPU platforms used in the evaluation. CPU/GPU baselines use PyTorch~2.2.1,
Python~3.10, and CUDA~12.2.
To ensure fairness, we use optimized CPU and GPU baselines with vectorized operations. GPU latency is measured after model
parameters are transferred to device memory and excludes host-side kernel-launch
overhead. For the CPU, we sweep 1 to 32 threads and report the
best-performing configuration. Where applicable, the baselines use bit-packed
HV representations and XOR-based operations. 

\begin{table}[t]
  \centering
  \caption{Specifications of Baseline Platforms.}
  \label{tab:baseline-platforms}
  \scriptsize
  \setlength{\tabcolsep}{2.5pt}
  \resizebox{\columnwidth}{!}{
  \begin{tabular}{lcccc}
    \toprule
    & \textbf{CPU} & \textbf{GPU} &
      \textbf{FPGA} & \textbf{FPGA (Edge)} \\
    \midrule
    Platform
    & 2$\times$ EPYC 9654
    & RTX 6000 Ada
    & Alveo U280
    & ZCU104 \\

    Frequency
    & 2.4 GHz
    & 3.11 GHz
    & 300 MHz
    & 300 MHz \\

    Peak Perf. (TFLOPS)
    & --
    & 91.1
    & 2.2
    & 0.26 \\

    On-chip Mem.
    & 768 MB L3
    & 96 MB L2
    & 8.9 MB BRAM
    & 1.4 MB BRAM \\

    Memory BW
    & 921.6 GB/s
    & 960 GB/s
    & 460 GB/s
    & 19.2 GB/s \\

    Memory
    & DDR5
    & GDDR6
    & HBM2
    & DDR4 \\
    \bottomrule
  \end{tabular}}
\end{table}

\subsubsection{Evaluation Metrics}
We report four key metrics: (i) \emph{Accuracy}: fraction of correctly
predicted outputs against ground truth; (ii) \emph{Inference latency}: average
end-to-end inference time per input, measured from the arrival of an image,
time-series sample, clustering sample, or genome query to the corresponding
output; (iii) \emph{Training latency}: average end-to-end training time per
input, measured from input encoding through the corresponding class or reference
HV update. FPGA latency is obtained from the Vitis Analyzer reports and CPU/GPU latency is measured using PyTorch’s built-in timing libraries; and (iv) \emph{Energy}: average dynamic energy per input, computed as the product of average dynamic device power during steady-state execution and the corresponding end-to-end inference latency. CPU and GPU power are measured relative to idle power using RAPL~\cite{rapl} and nvidia-smi~\cite{nvidia-smi}, while FPGA dynamic power is obtained from the post-route Vivado power tool~\cite{fpga_power}.

\subsection{Performance of FPGA-Optimized HDC Architectures}
\label{sec:eval-kernels}

\begin{table}[!t]
  \centering
  \caption{Resource utilization of the MNIST~\cite{deng2012mnist} image-classification~\cite{meshhd2026} design on ZCU104 at 300\,MHz.}
  \label{tab:util}
  \footnotesize
  \setlength{\tabcolsep}{4pt}
  \begin{tabular}{lrrrrr}
    \toprule
    & \textbf{LUT} & \textbf{FF} & \textbf{BRAM (18K)} & \textbf{DSP} & \textbf{URAM} \\
    \midrule
    Used        & 23,961  & 14,726  & 522     & 192     & 88 \\
    Available   & 230,400 & 460,800 & 624     & 1,728   & 96 \\
    Utilization & 10.40\% & 3.20\%  & 83.65\% & 11.11\% & 91.67\% \\
    \bottomrule
  \end{tabular}
\end{table}

\begin{table}[!t]
\centering
\caption{Comparing stored and recurrence-based HV encoding.}
\label{tab:spatial_encoding}
\footnotesize
\setlength{\tabcolsep}{3.5pt}
\begin{tabular}{lccc}
\toprule
\textbf{Encoding} &
\textbf{Configuration} &
\shortstack{\textbf{Latency}\\\textbf{(ms)}} &
\shortstack{\textbf{Stored Encoder Data}\\\textbf{(MB)}} \\
\midrule
Stored
& 512-bit streaming
& 4.52
& 15.7 (DDR) \\

Recurrence
& $FREQ\_DP=8,\ SP=1$
& 11.50
& 0.42 (BRAM) \\

Recurrence
& $FREQ\_DP=16,\ SP=1$
& 5.78
& 0.42 (BRAM) \\

Recurrence
& $FREQ\_DP=16,\ SP=2$
& \textbf{3.32}
& \textbf{0.42 (BRAM)} \\
\bottomrule
\end{tabular}
\end{table}

\begin{table*}[!t]
\centering
\caption{Comparison of stored and on-the-fly hypervector (HV) generation on the ZCU104. Latency is reported at 300\,MHz. Percentages indicate the change in dynamic power relative to the corresponding stored implementation.}
\label{tab:hv_generation_comparison}

\small
\setlength{\tabcolsep}{5pt}

\begin{tabular}{l r l r r r r r}
\toprule
\textbf{Dataset} &
\textbf{$D$} &
\textbf{HV Generator} &
\textbf{Latency ($\mu$s)} &
\textbf{LUT} &
\textbf{FF} &
\textbf{BRAM} &
\textbf{Power (mW)} \\
\midrule

MNIST~\cite{deng2012mnist} & 1,000 & Stored
& 6.697 & 196 & 170 & 48 & 18 \\

 & 1,000 & On-the-fly
& 6.707 & 207 & 292 & 0
& \textbf{7 ($\downarrow$61.1\%)} \\

\addlinespace

 & 2,000 & Stored
& 13.367 & 263 & 197 & 96 & 31 \\

 & 2,000 & On-the-fly
& 13.373 & 233 & 305 & 0
& \textbf{8 ($\downarrow$74.2\%)} \\

\addlinespace

 & 3,000 & Stored
& 20.037 & 334 & 229 & 144 & 46 \\

 & 3,000 & On-the-fly
& 20.040 & 266 & 308 & 0
& \textbf{8 ($\downarrow$82.6\%)} \\

\midrule

Hepta~\cite{hepta} & 1,024 & Stored random / stored level
& 6.860 & 234 & 256 & 3 & 8 \\

 & 1,024 & On-the-fly random / stored level
& 6.873 & 297 & 400 & 2
& \textbf{11 ($\uparrow$37.5\%)} \\

 & 1,024 & Stored random / on-the-fly level
& 6.873 & 441 & 386 & 1
& \textbf{11 ($\uparrow$37.5\%)} \\

 & 1,024 & On-the-fly random / on-the-fly level
& 6.867 & 515 & 519 & 0
& \textbf{13 ($\uparrow$62.5\%)} \\

\bottomrule
\end{tabular}
\end{table*}

\subsubsection{Stored and On-the-Fly HV Generation}

Table~\ref{tab:hv_generation_comparison} compares stored and on-the-fly HV
generation. The stored HV generation retains the codebook HVs in on-chip BRAM, whereas the on-the-fly implementation generates them at runtime using the architecture described in Section~\ref{sec:parallel_otf_generation} with $DP=1$. For MNIST, on-the-fly generation eliminates the BRAM required to store the base HVs while introducing negligible latency overhead. This results in dynamic power reduction of 61.1--82.6\% as $D$ increases from 1{,}000 to 3{,}000. For Hepta, the stored codebooks require only three BRAM blocks; therefore, replacing them with on-the-fly generation provides limited memory benefit while increasing logic and, in turn, dynamic power. These results show that on-the-fly generation reduces memory usage, but its power benefit is observed only for larger codebooks. Additionally, we compare the on-the-fly generator with \(E^3\)HDC~\cite{E3HDC}. \(E^3\)HDC's resource usage scales with \(D\), whereas our parameterized architecture decouples resource usage from \(D\) through configurable dimension parallelism \(DP\). At \(D=5{,}000\) on the ZCU104, our design consumes 0.817\,W at 300\,MHz, 44.6\% less than the 1.474\,W reported by \(E^3\)HDC at 100\,MHz.

\subsubsection{Stored and Recurrence-Based Spatial Encoding}

Table~\ref{tab:spatial_encoding} compares stored spatial encoding with
recurrence-based generation. The stored implementation at FP16 streams the complete 15.7\, MB precomputed basis over a 512-bit
interface, avoiding runtime basis generation. Compact recurrence avoids the
need for external basis storage by generating it during encoding. Here, $FREQ\_DP$ and $SP$ denote frequency- and scale-level parallelism, respectively, forming an $SP\times FREQ\_DP$ array of RPEs. Increasing $FREQ\_DP$ from 8 to 16 reduces the latency from 11.503 to
5.779\,ms, while $SP=2$ further reduces it to 3.319\,ms. Overall, recurrence-based spatial encoding eliminates external basis storage but incurs additional encoding
latency, which can be mitigated by increasing the number of dimensions and
spatial processing elements.

\subsubsection{Packed Streaming Similarity Search}

\begin{figure}[t]
  \centering
  \includegraphics[width=0.75\columnwidth]
    {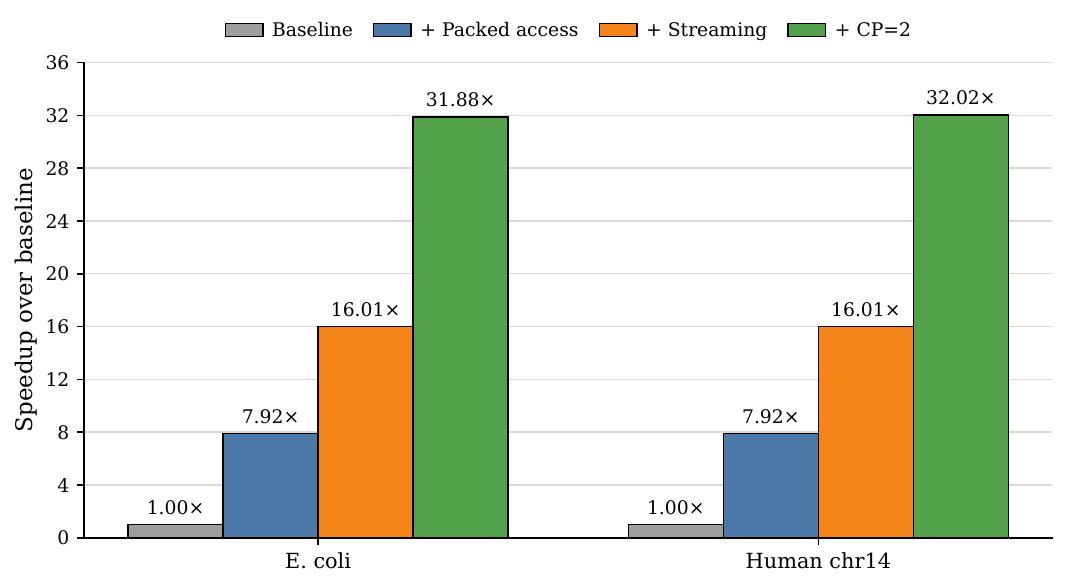}
  \caption{Performance of packed access and streaming similarity search. Speedups are relative to the baseline.}
  \label{fig:offchip-architecture}
\end{figure}

Figure~\ref{fig:offchip-architecture} evaluates the isolated off-chip
similarity-search kernel with $D=10{,}000$, $P=200$, and 32-bit reference HVs.
The baseline performs the genome-sequence search by fetching one reference HV per HBM channel access and immediately accumulating its contribution
to the similarity score, without explicit packing, buffering, or load--compute
overlap. Packed access exploits the 512-bit AXI port
width by transferring 16 reference elements per memory transaction, providing
a 7.92$\times$ speedup over the baseline. Streaming further overlaps reference
loading and similarity computation through FIFO-based dataflow, increasing the
overall speedup to 16.01$\times$. Vitis HLS supports automatic burst-port widening up to 512 bits
\cite{AMD_Vitis_HLS_UG1399}, therefore, in the U280 HBM implementation, we use a 512-bit AXI transfer interface per selected
channel. AXI SmartConnect then adapts the interface width to
the platform memory ports~\cite{AMD_SmartConnect_PG247}. 

\begin{table}[t]
\centering
\caption{Inference latency ($\mu$s) comparison. Values in parentheses denote the speedup achieved by the DSE-optimized FPGA design over Base, CPU, or GPU implementations.}
\label{tab:inference_dse}

\footnotesize
\setlength{\tabcolsep}{2.5pt}
\renewcommand{\arraystretch}{1.10}

\begin{tabular}{l r r r r}
\toprule
&
\multicolumn{2}{c}{\textbf{FPGA}} &
\multicolumn{2}{c}{\textbf{Baseline}} \\
\cmidrule(lr){2-3}
\cmidrule(lr){4-5}

\textbf{Application} &
\textbf{DSE-optimized} &
\textbf{Base} &
\textbf{CPU} &
\textbf{GPU} \\
\midrule

Time-series cls.
& \textbf{10.2} (1.0$\times$)
& 34.5 (3.4$\times$)
& 82.5 (8.1$\times$)
& 38.1 (3.7$\times$) \\

Clustering
& \textbf{2.4} (1.0$\times$)
& 41.3 (17.4$\times$)
& 65.2 (27.5$\times$)
& 36.5 (15.4$\times$) \\

Genome search
& \textbf{85.4} (1.0$\times$)
& 14{,}471.4 (169.4$\times$)
& 1{,}991.2 (23.3$\times$)
& 268.2 (3.1$\times$) \\

Image cls.
& \textbf{230.4} (1.0$\times$)
& 46{,}201.9 (200.6$\times$)
& 2{,}451.9 (10.6$\times$)
& 858.7 (3.7$\times$) \\

\bottomrule
\end{tabular}
\end{table}

\begin{table}[t]
\centering
\caption{Training latency ($\mu$s) comparison. Values in parentheses denote the speedup achieved by the DSE-optimized FPGA design over Base, CPU, or GPU implementations.}
\label{tab:training_dse}

\footnotesize
\setlength{\tabcolsep}{2.5pt}
\renewcommand{\arraystretch}{1.10}

\begin{tabular}{l r r r r}
\toprule
&
\multicolumn{2}{c}{\textbf{FPGA}} &
\multicolumn{2}{c}{\textbf{Baseline}} \\
\cmidrule(lr){2-3}
\cmidrule(lr){4-5}

\textbf{Application} &
\textbf{DSE-optimized} &
\textbf{Base} &
\textbf{CPU} &
\textbf{GPU} \\
\midrule

Time-series cls.
& \textbf{5.4} (1.0$\times$)
& 23.9 (4.5$\times$)
& 66.5 (12.4$\times$)
& 32.6 (6.1$\times$) \\

Clustering
& \textbf{1.3} (1.0$\times$)
& 45.6 (36.2$\times$)
& 62.6 (49.7$\times$)
& 34.6 (27.4$\times$) \\

Genome search
& \textbf{55.7} (1.0$\times$)
& 3{,}366.7 (60.4$\times$)
& 1{,}163.7 (20.9$\times$)
& 184.0 (3.3$\times$) \\

Image cls.
& \textbf{419.0} (1.0$\times$)
& 46{,}403.2 (110.8$\times$)
& 2{,}738.8 (6.5$\times$)
& 1{,}707.9 (4.1$\times$) \\

\bottomrule
\end{tabular}
\end{table}

\begin{table}[!t]
\centering
\caption{ZCU104 inference latency for the Base and DSE-optimized designs. Speedup is reported relative to the Base design.}
\label{tab:dse-e2e-performance}
\footnotesize
\setlength{\tabcolsep}{5pt}
\renewcommand{\arraystretch}{1.08}

\begin{tabular}{l r r r}
\toprule
\textbf{Application} & \textbf{Base ($\mu$s)} & \textbf{DSE-optimized ($\mu$s)} & \textbf{Speedup} \\
\midrule
Time-series cls. & 34.89 & 11.65 & 3.00$\times$ \\
Clustering & 43.44 & 6.53 & 6.65$\times$ \\
Genome search & 14{,}466.75 & 168.44 & 85.89$\times$ \\
Image cls. & 92{,}069.85 & 6{,}565.27 & 14.02$\times$ \\
\bottomrule
\end{tabular}
\end{table}

\begin{table}[!t]
\centering
\caption{Inference-latency comparison with prior works. Values in parentheses
show speedup over the corresponding prior work.}
\label{tab:existing-work-latency}
\footnotesize
\setlength{\tabcolsep}{4pt}
\renewcommand{\arraystretch}{1.08}
\resizebox{\columnwidth}{!}{%
\begin{tabular}{llrr}
\toprule
\textbf{Application} & \textbf{Prior work / platform} &
\textbf{Prior ($\mu$s)} & \textbf{This work ($\mu$s)} \\
\midrule
Image classification & \cite{meshhd2026} (RTX 2080 Ti) &
517.00 & 230.35 (2.24$\times$) \\
Time-series classification & \cite{aeneashdc2024} (ZCU102) &
310.60 & 11.65 (26.67$\times$) \\
Clustering & \cite{aeneashdc2024} (ZCU102) &
12.49 & 6.53 (1.91$\times$) \\
\bottomrule
\end{tabular}%
}
\end{table}

\begin{table}[t]
\centering
\caption{Application-level design-space reduction through DSE.}
\label{tab:dse-space-reduction}
\footnotesize
\setlength{\tabcolsep}{2.5pt}
\renewcommand{\arraystretch}{1.08}

\begin{tabular*}{\columnwidth}{
@{\extracolsep{\fill}}
p{0.25\columnwidth}
l
r
r
r
@{}}
\toprule
\textbf{Application} &
\textbf{Mode} &
\shortstack[r]{\textbf{Design-space}\\\textbf{size}} &
\shortstack[r]{\textbf{Feasible}\\\textbf{design points}} &
\shortstack[r]{\textbf{Pareto-optimal}\\\textbf{design points}} \\
\midrule

Time-series cls. & Inference
& 5{,}037{,}876
& 28{,}080
& 214 \\

Time-series cls. & Training
& 4{,}608
& 720
& 51 \\

Clustering & Inference
& 96{,}309
& 12{,}960
& 735 \\

Clustering & Training
& 81{,}920
& 12{,}480
& 429 \\

Genome search & Inference
& 403
& 260
& 162 \\

Genome search & Training
& 104
& 80
& 62 \\

Image cls. & Inference
& 625
& 529
& 483 \\

Image cls. & Training
& 4{,}375
& 625
& 441 \\

\bottomrule
\end{tabular*}
\end{table}

\subsection{DSE-Optimized Application Performance}
\label{sec:eval-applications}

For each application, the Base design is generated by \sys from the Python API specification with default architecture parameters for low resource usage and without DSE. For the DSE-optimized design, DSE retains the same application specification and selects architecture parameters to minimize estimated end-to-end latency under FPGA resource constraints, as described in Section~\ref{sec:dse}.

\subsubsection{Comparison with CPU/GPU Baselines}

\begin{figure}[t]
\centering
\includegraphics[width=0.75\columnwidth]{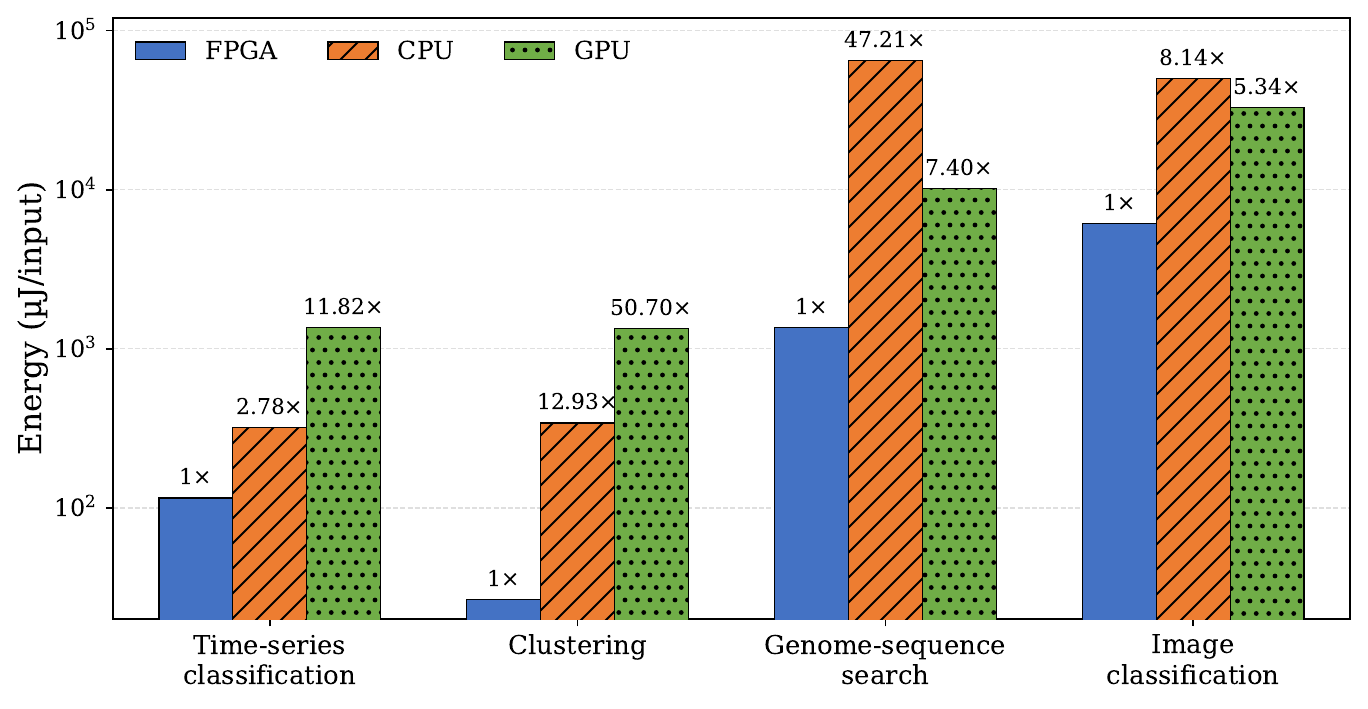}
\caption{Dynamic energy per inference for the DSE-optimized FPGA and optimized CPU/GPU baselines. Values above the bars are energy ratios normalized to the FPGA (1$\times$).}
\label{fig:dynamic-energy}
\end{figure}

Tables~\ref{tab:inference_dse} and~\ref{tab:training_dse} compare the DSE-optimized FPGA designs on the U280 at 300\,MHz against the optimized batch-one CPU and GPU baselines described in Section~\ref{sub:baseline_platforms}. For inference, \sys achieves 8.09--27.47$\times$ speedup over the CPU and 3.14--15.39$\times$ over the GPU. For training and reference construction, the corresponding speedups are 6.54--49.65$\times$ and 3.30--27.44$\times$. Clustering achieves the largest speedup in both comparisons. As shown in Figure~\ref{fig:dynamic-energy}, the DSE-optimized FPGA design reduces inference energy by 2.78--47.21$\times$ over the CPU and 5.34--50.70$\times$ over the GPU.
Unlike the CPU and GPU baselines, the DSE-optimized FPGA designs implement HDC operations directly in dedicated parallel datapaths. Pipelining overlaps successive operations within each input, and banked on-chip memories support concurrent accesses. DSE selects among the architectures in Section~\ref{sec:arch} and their configurations based on each application's computation and memory requirements.

\subsubsection{Comparison with Prior Work}

Table~\ref{tab:existing-work-latency} compares the DSE-optimized inference
latency with representative state-of-the-art HDC implementations. For image
classification, the DSE-optimized U280 design achieves a 2.24$\times$ speedup over
MeshHD~\cite{meshhd2026} on an RTX 2080 Ti. For time-series classification and clustering, the DSE-optimized ZCU104 designs achieve 26.67$\times$ and 1.91$\times$ speedup over AeneasHDC~\cite{aeneashdc2024}, a state-of-the-art HDC-FPGA library. For genome-sequence search, the prior PIM
accelerator~\cite{biohd2022} does not report per-query latency or provide
an open-source implementation, precluding a direct latency comparison.

\subsection{Portability}
\label{sec:eval-retargeting}

To evaluate portability across FPGA platforms, the same applications and DSE flow are retargeted to the ZCU104 using its resource and memory constraints. Table~\ref{tab:dse-e2e-performance} shows that the DSE-optimized designs reduce inference latency by 3.00--85.89$\times$ relative to the Base designs. Table~\ref{tab:util} further shows that the resource-intensive image-classification design remains within the ZCU104 resource capacity. These results show that \sys can reuse the same application and DSE flow across FPGA platforms while adapting the hardware configuration to the target device.

\subsection{Productivity}
\label{sec:eval-exploration}

\begin{figure}[t]
\centering
\includegraphics[width=\columnwidth]{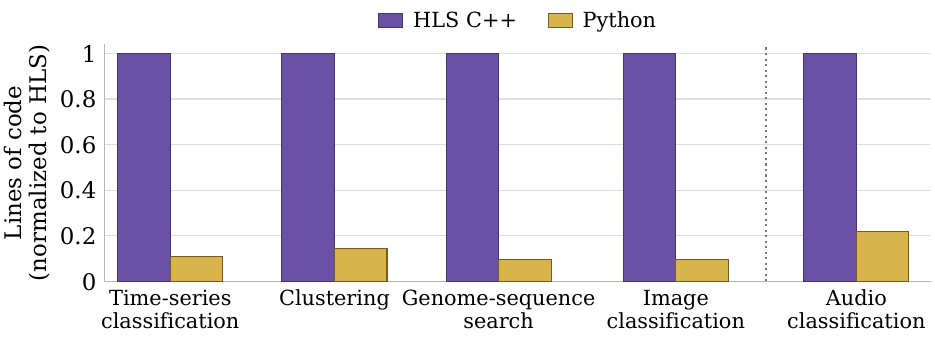}
\caption{User programming effort comparison between \sys Python and HLS C++ code.}
\label{fig:user_pgm_effort}
\end{figure}

\begin{figure}[t]
\centering
\includegraphics[width=0.6\columnwidth]{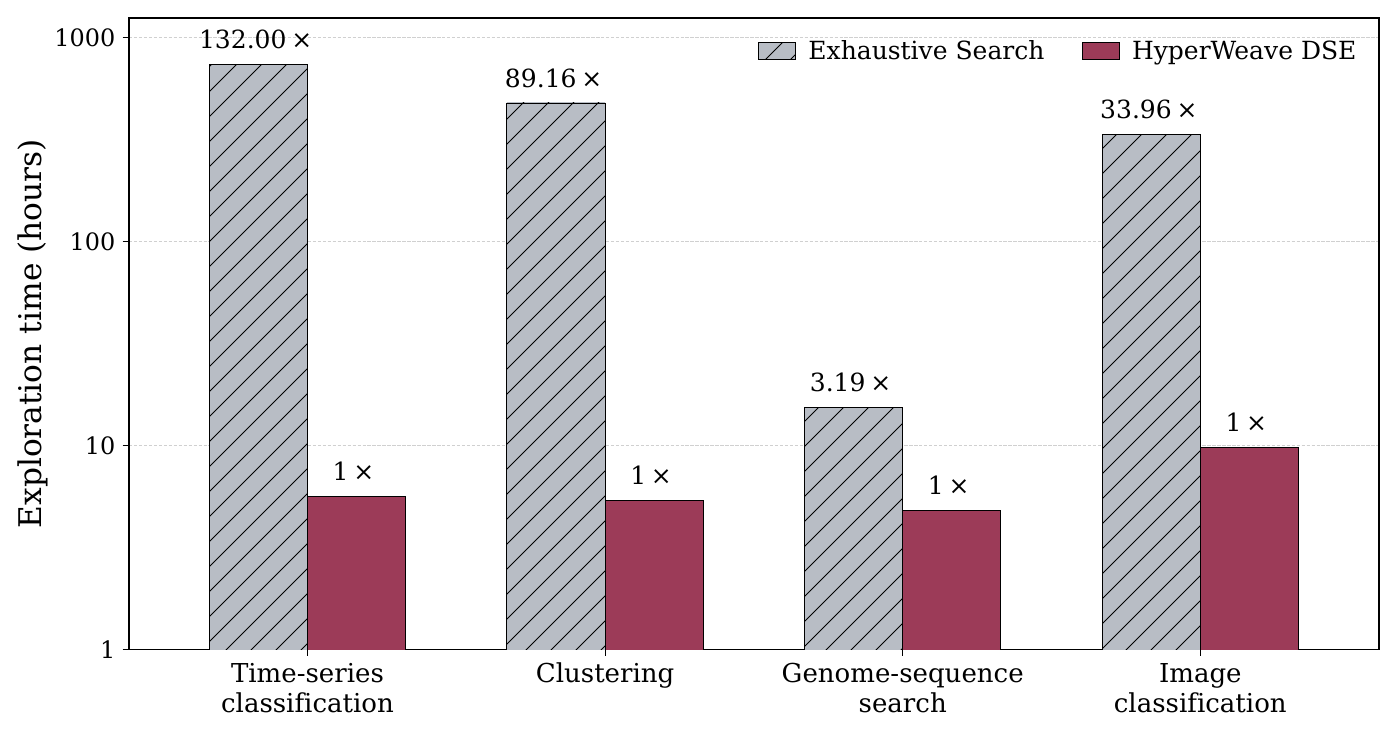}
\caption{Exploration time comparison between exhaustive search and \sys DSE}
\label{fig:dse-exploration-time}
\end{figure}

We evaluate productivity through user programming effort, measured using lines of code (LOC)~\cite{huang2021pylog}, and DSE efficiency, measured through design-space reduction and exploration time. Figure~\ref{fig:user_pgm_effort} shows that the user-written \sys Python code requires, on average, 88.8\% fewer lines than the \sys generated HLS C++ code across four applications. For audio classification, \sys requires 78.3\% fewer lines than the user-written HLS C++ code from Hyle~\cite{hyle2024}. These results show that \sys enables users to compose HDC applications with less code while automatically generating optimized FPGA designs (Tables~\ref{tab:training_dse} and~\ref{tab:inference_dse}).
Table~\ref{tab:dse-space-reduction} reports the application-level design-space size, feasible design points satisfying application requirements, timing, and FPGA resource constraints, and Pareto-optimal points representing non-dominated latency--resource tradeoffs. For time-series classification inference, DSE reduces 5{,}037{,}876 design points to 28{,}080 feasible and 214 Pareto-optimal points, avoiding manual evaluation of individual configurations. As shown in Figure~\ref{fig:dse-exploration-time}, \sys reduces exploration time by 3.19--132$\times$ compared with exhaustive exploration. Offline target-specific characterization requires 6.17\,h on average, while application-level DSE takes 0.84\,s.

\section{Conclusion}

{\looseness=-1 We presented \sys, a Python-to-FPGA framework for HDC that combines application-level composability with automatic FPGA optimization. Across four applications, DSE-optimized designs achieve up to 27.47$\times$ CPU and 15.39$\times$ GPU speedup. \sys further reduces programming and design-space exploration effort while enabling portability of the user application and DSE flow across data-center and edge FPGAs.
\par}
\emph{AI Disclosure.} Generative AI tools were used for assistance in improving the presentation of this manuscript.
\bibliographystyle{ACM-Reference-Format}
\bibliography{Reference}

\end{document}